\documentclass[letterpaper]{article}
\usepackage[preprint]{aaai2027}
\usepackage[hyphens]{url}
\usepackage{graphicx}
\usepackage{natbib}
\usepackage{amsmath}
\usepackage{amssymb}
\usepackage{booktabs}
\usepackage{algorithm}
\usepackage{algorithmic}
\usepackage{xcolor}
\title{WikiSetRisk: Bounded Graph-Conditioned Evidence-Set Retrieval for LLM-Compiled Wikis}
\author{
Xingyu Chen\textsuperscript{\rm 2},
Shuming Zhang\textsuperscript{\rm 3},
Shuhan Zhang\textsuperscript{\rm 2},
GuangYu Wu\textsuperscript{\rm 2},
Yongxuan Lai\textsuperscript{\rm 1}\corresponding
}
\affiliations{
\textsuperscript{\rm 1}School of Information, Renmin University of China,\\
No. 59, Zhongguancun Street, Haidian District, Beijing 100872, P. R. China\\
\textsuperscript{\rm 2}Xiamen University, Xiamen, China\\
\textsuperscript{\rm 3}Beijing Institute of Technology, Beijing, China\\
laimxy@ruc.edu.cn
}

\begin{document}
\maketitle

\begin{abstract}
LLM-compiled Wikis turn source collections into linked pages that retrieval
agents can navigate.  Under a hard read budget, however, the agent must choose
jointly sufficient pages before seeing their contents: one missing bridge can
break multi-hop reasoning, while exposing graph structure on every query adds
cost.  This creates a pre-read action-allocation problem between never and
always using the graph.  To address this allocation problem, we present
\textsc{WikiSetRisk}, a no-training
controller that makes graph-conditioned retrieval a selective, bounded
second-stage action.  It first selects a joint evidence set from an anonymous
page directory, then uses a gold-free structural opportunity score to permit at
most one graph-aware proposal.  A constraint-checked acceptance rule adopts the
proposal only when it is valid and has greater induced-edge support.  On 350 prospectively
frozen, question-organized and query-withheld MuSiQue artifacts,
\textsc{WikiSetRisk} improves Page Complete@5 over the
primary policy by 4.57 points (95\% CI $[2.00,7.43]$), with the direction
preserved by source-span and blind human-verified audits.  A dated-snapshot
mechanism bank isolates a 4.29-point gain from graph input over matched-call
no-link self-refinement ($[2.00,6.86]$).  The graph-specific effect remains
positive across frozen candidate orders (+3.05 points pooled) and controlled
expansion from 20 to 200 candidates (+6.04 points pooled).  The controller uses
32.4\% fewer tokens than always refining, while HotpotQA and DeepSeek-V4-Pro
preserve the retrieval direction.  Together, these results establish one
bounded graph-conditioned retrieval action as an effective and auditable
strategy for complete evidence-set acquisition in the controlled pre-read layer
of LLM-compiled Wikis.
\end{abstract}

\noindent\textbf{Content areas:} Natural Language Processing; Data Mining and
Knowledge Management; Knowledge Representation and Reasoning.

\section{Introduction}

\begin{figure*}[t]
  \centering
  \includegraphics[width=0.90\textwidth]{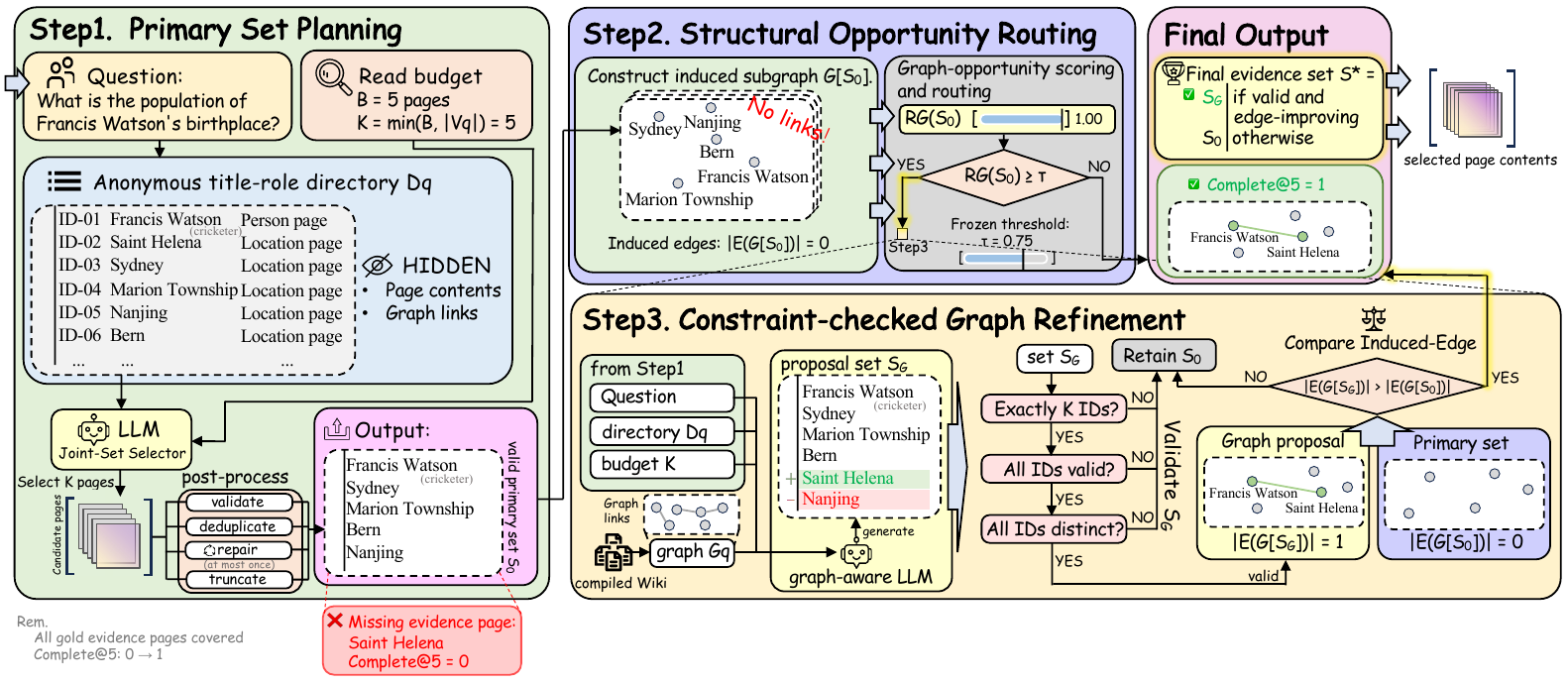}
  \caption{\textsc{WikiSetRisk}'s pre-read workflow on a held-out MuSiQue case.
  Primary planning misses Saint Helena; the structural opportunity gate permits
  one graph proposal; and constraint checks accept the valid, edge-improving
  set, raising Page Complete@5 from 0 to 1.  Gold labels are expository only.}
  \label{fig:motivated}
\end{figure*}

LLM-compiled Wikis are emerging as an agent-native alternative to flat
retrieval indexes.  They compile source documents into pages, summaries,
aliases, links, and source references that an agent can search and
navigate~\citep{llmwiki2026,vectorwiki2026,corpus2skill2026}.  Their structure is
especially valuable when a query requires several pages but the agent may read
only a small number.  Consider the held-out MuSiQue question
``What is the population of Francis Watson's birthplace?''  The required pages
are \emph{Francis Watson (cricketer)} and \emph{Saint Helena}.  A title--role
selector retains the cricketer page but misses Saint Helena.  A graph-aware
proposal follows the compiled relation between them and completes the set.
Figure~\ref{fig:motivated} shows the frozen actions for this case.
The missing bridge exposes the central decision: can the agent spend one
additional graph action to repair joint evidence coverage without making graph
retrieval the default?

The bottleneck is not graph construction alone, but complete evidence-set
acquisition.  Structured retrieval organizes evidence through links, trees, or
graphs, yet this structure does not decide which small set should be read.
Graph traversal methods such as PPR favor structurally central neighborhoods,
whereas listwise LLM rankers favor entries that appear individually relevant
to the question~\citep{graphrag2024,lightrag2024,rankgpt2023}.  Both can return
redundant pages under a hard budget.  SetR explicitly moves from ranking to
set selection~\citep{setr2025}, but it reads candidate passages before
selection and trains a specialized selector.  In a compiled-Wiki agent, page
contents may be charged only after selection; the policy must therefore act
from an anonymous title--role directory and optional link metadata.

We study this missing decision as \emph{pre-read budgeted Wiki navigation}.
Given a question, a
compiled page graph, and a budget $B$, a selector must choose at most $B$ pages
before reading their contents.  The goal is not merely to maximize the sum of
per-page relevance scores, but to cover all gold evidence needs jointly.  The
retrieval policy must therefore allocate graph access under uncertainty rather
than assume that graph reasoning is either free or always useful.

This allocation creates a quality--cost tension.  Always exposing the link
neighborhood enlarges the prompt and
may pull selection toward a coherent but irrelevant subgraph.  Never exposing
it prevents the selector from exploiting cross-page structure.  Moreover, an
LLM action can under-fill the requested cardinality, so an apparent retrieval
gain may silently depend on fallback.  A credible controller must therefore
separate proposal value, routing value, validation, and fallback.

To address this problem, we propose \textsc{WikiSetRisk}.  It first runs SetNav-CR, a
compact joint set action followed by validity-preserving cardinality repair.  A
gold-free structural opportunity score then routes at most one graph-aware
proposal over anonymous page links.  Constraint-checked selection uses the
proposal only when it satisfies the selection-validity conditions and strictly
increases induced-edge support; otherwise the primary action is retained.  The
resulting pipeline turns graph-conditioned retrieval into a bounded, auditable
second-stage action between the NeverGraph and AlwaysGraph extremes.  This replacement is query-local: it changes only the temporary
evidence set and never modifies compiled pages, links, or persistent knowledge.

Our contributions are fourfold.  First, we identify and formulate a retrieval
bottleneck in LLM-compiled Wikis: selecting a complete evidence set before
paying page-reading cost, where success requires joint coverage rather than
individually relevant pages (Problem Formulation).
Second, we develop a no-training adaptive retrieval controller that combines
joint set selection, a structural opportunity score, one bounded graph
proposal, and constraint-checked proposal acceptance with explicit validity and
cost invariants (Method).  Third, a
prospective evaluation improves Page Complete@5 by 4.57 points over the primary
policy, with consistent source-span and blind human-verified gains (Results).
Fourth, matched-call, order, candidate-size, cross-dataset, and cross-model
audits isolate the contribution of graph structure and characterize its
quality--cost operating point (Results).

\section{Related Work}

\paragraph{Structured and compiled-Wiki retrieval.}
RAG augments generation with externally retrieved passages~\citep{rag2020}.
RAPTOR organizes recursive summaries in a tree~\citep{raptor2024}; GraphRAG
constructs entity graphs and community summaries~\citep{graphrag2024};
LightRAG combines graph and vector retrieval~\citep{lightrag2024}; and
HippoRAG-style systems use memory-inspired graph structure~\citep{hipporag2025}.
BrowseNet builds a shared graph of chunks and retrieves query-specific
subgraphs by structural and semantic traversal~\citep{browsenet2026}.
LLM-Wiki and corpus-to-skill work instead compile corpora into navigable pages
or skills~\citep{llmwiki2026,corpus2skill2026}.  WiCER studies the complementary
compilation problem, iteratively diagnosing and restoring omitted
facts~\citep{wicer2026}.  These methods organize or explore the corpus but leave
unresolved the downstream decision of selectively exposing links for one
pre-read page-set action under a strict budget.

\paragraph{Ranking and set selection.}
RankGPT treats an LLM as a listwise reranking agent~\citep{rankgpt2023}.
Such methods primarily optimize an ordered list of individually relevant
passages.  SetR argues that complex queries require selecting passages that
jointly satisfy explicit information requirements~\citep{setr2025}.  OptiSet
jointly trains set selection and set-level ranking from generator
utility~\citep{optiset2026}; CARROT (formerly CORAG) uses MCTS to search
correlated chunk combinations under a cost constraint~\citep{carrot2026}.
HKVM-RAG organizes fixed-budget multi-hop evidence with hypergraph keys
constructed from passage-level tuples~\citep{hkvmrag2026}.
These methods optimize combinations with passage contents available.  Our
challenge arises before any passage is read, when the selector must acquire a
complete evidence set under uncertainty.  It sees only titles and roles, uses
no task-specific training, and permits one graph proposal.  We compare
SetR-inspired Dir-K and Listwise-Dir-K adaptations under this common pre-read
interface.

\paragraph{Adaptive evidence acquisition.}
InteGround shows that undirected retrieval planning can add noise in
multi-evidence grounding~\citep{integround2025}.  AB-RAG decides whether to
stop or retrieve from answer and evidence confidence under a fixed
budget~\citep{abrag2026}, while cost-aware RAG chooses among evidence-access
tiers~\citep{costaware2026}.  Graph systems adapt depth or retrieval mode:
A2RAG, ARK, and S2G-RAG iteratively assess sufficiency or explore
neighborhoods~\citep{a2rag2026,ark2026,s2grag2026}; EA-GraphRAG routes among
dense, graph, and fusion pipelines~\citep{eagraphrag2026}; and RouteRAG learns
multi-turn text, graph, and answer actions~\citep{routerag2026}.
RLM-on-KG combines heuristic and LLM-controlled multi-hop exploration over a
mention graph~\citep{rlmonkg2026}.
These systems route retrieval modes or iteratively acquire evidence.
\textsc{WikiSetRisk} instead isolates the earlier title/role-only allocation
decision, allows at most one graph proposal, and audits routing separately from
proposal and acceptance value.  Table~\ref{tab:novelty} contrasts these access
interfaces and interaction bounds.

\begin{table*}[t]
\centering
\small
\setlength{\tabcolsep}{4pt}
\begin{tabular}{@{}lllll@{}}
\toprule
Method & Decision unit & Candidate access & Graph interaction & Interaction bound \\
\midrule
OptiSet & passage set/rank & passage contents & none & trained set-listwise policy \\
CARROT & ordered chunk set & passage contents & MCTS correlation search & cost-constrained search \\
BrowseNet & query subgraph & chunk text/embeddings & adaptive traversal & shared-corpus retrieval \\
EA-GraphRAG & retrieval pipeline & query syntax & dense/graph/fusion route & query-level routing \\
RouteRAG & text/graph/answer action & retrieved evidence & hybrid retrieval & RL-trained multi-turn policy \\
\midrule
\textbf{WikiSetRisk (Ours)} & pre-read page set & title/role; gated links & one graph proposal & no training; at most one refinement \\
\bottomrule
\end{tabular}
\caption{Comparison of candidate access, graph interaction, and interaction
bounds in the closest retrieval decision formulations.  \textsc{WikiSetRisk}
isolates title/role-only pre-read set selection, one bounded graph proposal, and
separately auditable routing and proposal-acceptance decisions.}
\label{tab:novelty}
\end{table*}

\section{Problem Formulation}

Let $G_q=(V_q,E_q)$ be the compiled Wiki graph for question $q$.  Before page
reading, the selector observes an anonymous directory
$D_q=\{(i_v,t_v,r_v):v\in V_q\}$ containing an ID, title, and page role.  It
must return $S_q\subseteq V_q$ with
\begin{equation*}
K_q=\min(B,|V_q|), \qquad |S_q|=K_q.
\end{equation*}

Page contents are hidden during the primary action.  Links are hidden until a
query passes the edge-sparsity gate.

Let $Y_q\subseteq V_q$ denote the gold evidence pages.  We report evidence
recall and complete-set coverage:
\begin{align*}
\mathrm{Recall@B}(S_q)&=\frac{|S_q\cap Y_q|}{|Y_q|},\\
\mathrm{Complete@B}(S_q)&=\mathbb{I}[Y_q\subseteq S_q].
\end{align*}
Among these metrics, Complete@B is primary because a multi-hop reader may fail when even
one required page is missing.  Compilers can rename, split, or merge sources,
so we also treat each supporting source span as a requirement whose equivalence
set contains every compiled page explicitly referencing that span.
SourceSpanComplete@B is one iff the selected pages intersect every such set.
For the 24 rows requiring semantic review, a frozen human overlay uses the
explicit span set when present, a validated singleton page when the span is
absent but its fact is preserved, and an empty set for an invalid mapping.
HumanVerifiedComplete@B intersects every resulting set and is reported as a
post-freeze measurement sensitivity analysis.
We additionally report recall, selector tokens, latency, fallback frequency,
invalid IDs, and answer EM/F1 under a fixed reader.

\subsection{Policy Factorization and Refinement Benefit}

A retrieval controller is factored into a gate $g_q\in\{0,1\}$, proposal
operator $P$, and proposal selector $A$.  For a frozen primary action $S_q^{(0)}$,
the resulting policy is
\begin{equation*}
S_q(g,P,A)=
\begin{cases}
A(P(q,D_q,G_q),S_q^{(0)}), & g_q=1,\\
S_q^{(0)}, & g_q=0.
\end{cases}
\end{equation*}
This factorization prevents a better proposal prompt from being mistaken for a
better router.  In a full-information bank, both primary and proposed actions
are observed once under the same frozen API configuration.  For fixed $P,A$,
we define
\begin{align}
Y_{0q}&=\mathrm{Complete}(S_q^{(0)}),\nonumber\\
Y_{1q}&=\mathrm{Complete}(A(P_q,S_q^{(0)})),\nonumber\\
\Delta_q&=Y_{1q}-Y_{0q}.
\label{eq:benefit}
\end{align}
Equation~\eqref{eq:benefit} makes $\Delta_q=1$ a proposal win, $-1$ a harm,
and zero a tie.  A gate should
identify wins while controlling harms, not merely predict $Y_{0q}=0$.  With
normalized proposal cost $C_q$, we summarize quality--cost preferences by
\begin{equation}
V_\lambda(g)=\frac{1}{N}\sum_q
\left(Y_{0q}+g_q\Delta_q-\lambda g_q C_q\right).
\label{eq:utility}
\end{equation}
We use Equation~\eqref{eq:utility} only for the reported token-normalized
utility sweep; no value of $\lambda$ selects the primary gate.

\section{Method}

\textsc{WikiSetRisk} follows a simple four-step flow: select and repair a joint
base set, conditionally request one graph-aware alternative when structural
support is sparse, and accept it only if valid and structurally stronger.
Algorithm~\ref{alg:wikisetrisk} and the following subsections define this
bounded decision.

\subsection{Pre-Read Joint Evidence Planning}

We randomly permute the directory with a frozen seed and replace pages by
anonymous IDs.  The primary selector receives only $q$ and $D_q$ and is
instructed to emit a compact JSON action containing exactly $K_q$ IDs and a
confidence value.  The instruction asks for a jointly sufficient set rather
than a per-page ranking:
\begin{equation*}
S_q^{(0)}=\arg\max_{S\subseteq V_q,\,|S|=K_q} U(S\mid q,D_q),
\end{equation*}
where $U$ is implemented by an off-the-shelf LLM without task-specific
training.

\subsection{Validity-Preserving Cardinality Repair}

We validate IDs, remove duplicates, and truncate overflow.  If the model
returns $m<K_q$ valid pages, the missing cardinality is
$d_q=K_q-m$.  The controller performs at most one repair call over the
remaining IDs, asking for exactly $d_q$ pages.  A deterministic fallback fills
any residual slots, but model-only metrics exclude fallback pages.  We record
the primary action, repair action, and fallback separately and include every
call in latency and token cost.

\subsection{Structural Graph-Retrieval Opportunity Gate}

Let $H_q=G_q[S_q^{(0)}]$ be the undirected subgraph induced by the repaired
primary set.  When compiled links encode cross-page dependencies, fragmentation
marks cases in which exposing those links may change the joint selection.
Every connected $K_q$-node graph requires at least $K_q-1$ edges.  For
$K_q>1$, this necessary condition yields the normalized edge-sparsity score
\begin{equation}
R_G(S_q^{(0)})=
1-\frac{\min(|E(H_q)|,K_q-1)}{K_q-1}.
\label{eq:risk}
\end{equation}
We set $R_G=0$ for the trivial case $K_q=1$.  Only queries with
$R_G(S_q^{(0)})\geq\tau$ receive graph-conditioned retrieval.  We fix
$\tau=0.75$.  The discrete MuSiQue rule $|E(H_q)|\leq1$ was recorded in a
mechanism-development protocol before any graph-proposal API call, then transferred
unchanged to the zero-overlap 360-question prospective confirmation.  For
$K_q=5$, $\tau=0.75$ is exactly this rule rather than a threshold fitted on the
350 scored artifacts.  It also yields the HotpotQA rule $|E(H_q)|=0$ for
$K_q=2$.  Equation~\eqref{eq:risk}
therefore applies the same budget-normalized criterion in both settings.

\paragraph{One-sided structural signal.}
For $K_q>1$ and $|S|=K_q$, $R_G(S)>0$ certifies that $G_q[S]$ is disconnected
because it has fewer than $K_q-1$ edges.  The converse need not hold: a dense
local clique can coexist with an isolated selected node while reaching
$K_q-1$ edges.  Fragmentation does not diagnose evidence incompleteness: a
complete set may contain disconnected extra pages, while a connected set may
still omit required evidence.  We therefore use $R_G$ only as a gold-free
routing score for the marginal value of a second graph-conditioned retrieval
action, not as an estimate of $\Pr(S_q^{(0)}\text{ is incomplete})$.  Component
and largest-connected-component scores are evaluated as exploratory
alternatives.

For completeness, those alternatives are
\begin{align*}
R_{\mathrm{cc}}(S)&=\frac{c(G[S])-1}{K-1},\\
R_{\mathrm{lcc}}(S)&=1-\frac{|\operatorname{LCC}(G[S])|}{K},
\end{align*}
where $c(\cdot)$ counts connected components.  Matched-rate variants trigger
the same number of questions as EdgeGate, while the natural component rule
triggers whenever $c(G[S])>1$.  These scores are analyzed after freezing the
edge rule and are not used to choose the reported primary method.

\subsection{Constraint-Checked Proposal Acceptance}

For a triggered query, we provide anonymous neighbor IDs in addition to title
and role and request one complete proposal $S_q^{(G)}$.  Let
$C_q(S)=\mathbb{I}[S\subseteq V_q\land |S|=K_q]$ denote valid cardinality and
$e_q(S)=|E(G_q[S])|$ induced-edge support.  The proposal-acceptance decision is
\begin{equation}
\label{eq:accept}
S_q^*=\begin{cases}
S_q^{(G)}, & C_q(S_q^{(G)})=1\ \land\ e_q(S_q^{(G)})>e_q(S_q^{(0)}),\\
S_q^{(0)}, & \text{otherwise.}
\end{cases}
\end{equation}
Before evaluating $C_q$, the graph output undergoes the same ID validation,
deduplication, and overflow truncation as the primary action, but no repair or
fallback.  A normalized proposal with fewer than $K_q$ distinct valid IDs is
rejected and the repaired primary action is retained.
The acceptance rule in Equation~\eqref{eq:accept} uses neither gold
evidence nor page contents.  Together with cardinality repair, it enforces two deterministic
invariants: every returned action contains exactly $K_q$ valid IDs, and every
selected proposal strictly increases induced-edge support.  Rejected proposals
cannot alter the primary action.  In Figure~\ref{fig:motivated}, it accepts the
Francis Watson--Saint Helena proposal because it is valid and raises induced-edge
support from zero to one.  The worst-case number of selector calls is three:
one primary, one repair, and one graph proposal.  Algorithm~\ref{alg:wikisetrisk}
gives the complete bounded controller.

\begin{algorithm}[t]
\caption{\textsc{WikiSetRisk} bounded evidence-set refinement}
\label{alg:wikisetrisk}
\begin{algorithmic}[1]
\REQUIRE Question $q$, directory $D_q$, graph $G_q$, budget $B$, threshold $\tau$
\STATE $K\leftarrow\min(B,|V_q|)$
\STATE $S_0\leftarrow\textsc{JointSetAction}(q,D_q,K)$
\STATE $S_0\leftarrow\textsc{ValidateAndRepair}(S_0,D_q,K)$
\IF{$K\leq1$}
  \RETURN $S_0$
\ENDIF
\STATE $R\leftarrow1-\min(|E(G_q[S_0])|,K-1)/(K-1)$
\IF{$R<\tau$}
  \RETURN $S_0$
\ENDIF
\STATE $S_G\leftarrow\textsc{GraphProposal}(q,D_q,G_q,K)$
\IF{$S_G$ has exactly $K$ valid IDs and $|E(G_q[S_G])|>|E(G_q[S_0])|$}
  \RETURN $S_G$
\ENDIF
\RETURN $S_0$
\end{algorithmic}
\end{algorithm}

\subsection{Complexity and Cost Bound}

Score computation and proposal acceptance require one scan of selected nodes and their
incident edges, $O(K_q+|E(H_q)|)$ local time.  A graph proposal serializes the
available directory and links, requiring $O(|V_q|+|E_q|)$ prompt construction
in the main implementation.  For larger directories, we also evaluate a
deployment variant that restricts graph and no-link proposals to the same
deterministic frontier $F_q$: selected pages, their one-hop neighbors, and
stable-order fill up to a frozen cap $M$.  Its proposal serialization is
$O(M+|E(G_q[F_q])|)$.  The candidate-size stress test evaluates whether this
frontier keeps proposal-side cost bounded as the visible directory grows.  The
controller makes one primary call, at most one repair call, and at most one
graph-proposal call.  Token and latency accounting
includes calls whose outputs are rejected, preventing discarded proposals from
disappearing from the cost ledger.

\section{Experimental Setup}

\paragraph{Datasets and compilation.}
We use MuSiQue~\citep{musique2022} and HotpotQA~\citep{hotpotqa2018}.
For the prospective MuSiQue arm, we froze 360 previously unused questions,
balanced across 2-, 3-, and 4-hop strata.  GLM-5.2 compiled each question's
benchmark context into Wiki pages while withholding the query and supporting
labels.  This controlled, question-organized compilation isolates navigation
quality from query leakage and open-corpus indexing.  Before navigation, 350
artifacts
passed a frozen graph-evaluable gate (97.22\%); all and only these artifacts
form the navigation set.  HotpotQA supplies a separate frozen holdout of 120
graph-evaluable artifacts.

\paragraph{Compiler isolation and audit.}
The compiler receives source contexts but neither queries nor supporting-fact
labels.  A frozen graph-evaluable gate accepted 350 of 360 MuSiQue artifacts
before any navigation output was inspected; nine requests were unparsable and
one was rejected by the provider.  Accepted artifacts contain a median of 20
pages and 10 links.  Compiler validity is measured separately from navigation
quality; the full audit is supplementary.

\paragraph{Gold mapping and populations.}
The 350 artifacts contain 1,051 supporting-span requirements.  Provenance
mapping resolves 1,014 by exact page title and 37 by exact source reference;
explicit source-span equivalence sets cover 98.48\%.  Model-only page scoring
is primary, with deterministic fallback reported as a sensitivity analysis.
A blind reviewer adjudicated all 24 ambiguous or span-missing rows without
removing invalid compiler outputs from the denominator.  Mapping and
adjudication details are supplementary.

\paragraph{Models and budgets.}
The prospective arm ran on 2026-07-12 using the Qwen3.7-Plus provider alias
with thinking disabled, temperature zero, and a frozen candidate permutation.  Its call date and
raw outputs are retained; we do not retroactively equate the alias with a dated
snapshot.  The mechanism bank uses qwen3.7-plus-2026-05-26 and observes one
frozen API realization for every primary, graph, and no-link self-refinement
action.  MuSiQue uses $B=5$ and HotpotQA $B=2$.  We replicate the historical
MuSiQue comparison with the Qwen3.7-Max provider alias and separately freeze a DeepSeek-V4-Pro
cross-family arm under the same pre-read interface.  The latter obtains its own
Primary actions and dynamic trigger set.  No selector is fine-tuned.

\paragraph{Baselines.}
SetNav-CR is the joint action plus bounded repair without graph refinement.
SetR-inspired Dir-K identifies information requirements and selects a fixed
set through the same restricted directory interface~\citep{setr2025}.
Listwise-Dir-K is a post-confirmation RankGPT-style one-call baseline
~\citep{rankgpt2023}.  Zero-API controls are title BM25 and a frozen procedure
that takes two title-BM25 seeds and performs deterministic BFS expansion.
Stronger post-confirmation diagnostics use title-BM25 personalized PageRank
(damping .85), title-level MMR, and a relevance--connectivity beam set search
with beam width 128 and a frozen primary connectivity weight of one.  We report
the complete $\lambda\in\{.25,.5,1,2\}$ sensitivity curve rather than selecting
its best value after scoring.

The full proposal bank enables offline replay of NeverGraph, AlwaysGraph,
matched-rate RandomGate (100 seeds), primary-confidence routing, and the frozen
EdgeGate.  Every routed policy uses the same validation and edge-gain
proposal acceptance.  EdgeGate-Self replaces graph input by a matched-call no-link
self-refinement.  Component and largest-connected-component gates are
exploratory because they were introduced after inspecting earlier results.

OneStep-SufficiencyGraph is a constrained adaptation of evidence-sufficiency
controllers such as A2RAG rather than a reproduction of its iterative system.
Its joint primary action emits the same $K$ IDs plus a Boolean graph request
and one missing information need; a request permits the same single graph
proposal and acceptance rule.  It sees no page contents and obeys the same budget.
Matched confidence and random routers trigger exactly as often.

\paragraph{Robustness protocols.}
The candidate-order audit freezes permutations 1, 4, and 7 for all 350
MuSiQue artifacts and reruns Primary, Graph, and matched Self actions under the
dated snapshot.  Its pooled interval resamples qids after averaging the three
within-qid paired effects.  Separately, a stable-hash 120-qid pilot expands
directories with nested, query-blind pages sampled from other artifacts to
sizes 20, 50, 100, and 200.  Original pages and mappings remain fixed; Graph
and Self receive the same frontier with $M=40$.  This design isolates
candidate-size robustness from indexing and compiler changes.

\paragraph{Statistics and integrity.}
Page Complete@5 is the sole primary endpoint.  The prospective protocol
prespecified comparisons with SetNav-CR and SetR-inspired Dir-K; span and
human overlays, replications, reader scores, structural diagnostics, and the
proposal-bank analyses are secondary, sensitivity, or mechanism results.  All
fixed-policy comparisons use 5,000 paired question bootstraps.  The random
comparison additionally resamples random seeds.  Artifacts and protocols were
hashed before API calls; errors and fallback remain in the audit files.
Separately frozen follow-ups are mechanism tests rather than new benchmark
samples.  Exact paired-binomial tests accompany the two preselected central
contrasts; exploratory gate comparisons receive no $p$-values.  Full integrity
and timing-claim criteria are supplementary.

\section{Results}

\subsection{Prospective MuSiQue Confirmation}

The prospective arm tests whether the frozen controller improves complete
evidence acquisition on query-withheld artifacts unseen during mechanism
development.  Table~\ref{tab:main} reports model-only retrieval:
\textsc{WikiSetRisk} reaches 62.86\% Complete@5 and 64.86\%
SourceSpanComplete@5.  Relative to
SetNav-CR, the paired gains are +4.57 points for page identity (95\% CI
$[2.00,7.43]$; 20 wins, 4 losses) and +3.43 for source spans
($[0.86,6.00]$; 17 wins, 5 losses).  HumanVerifiedComplete is 65.43\% versus
61.43\%, a +4.00-point gain ($[1.43,6.86]$; 19 wins, 5 losses).  The page-level gains over SetR-inspired
Dir-K and post-confirmation Listwise-Dir-K are +6.57 ($[2.29,10.86]$) and
+7.43 ($[3.43,11.44]$), respectively.  Final-policy scoring with fallback
preserves the direction: +4.29 page points and +3.14 source-span points over
SetNav-CR, with both interval lower bounds above zero.  The exact
paired-binomial check for the central page-level contrast gives $p=.00154$.

\begin{table}[t]
\centering
\small
\setlength{\tabcolsep}{4pt}
\begin{tabular}{@{}lrrrr@{}}
\toprule
Method & Page & Span & Human & API tok. \\
\midrule
Listwise-Dir-K & 55.43 & 57.71 & 58.29 & 458.1 \\
SetR-inspired Dir-K & 56.29 & 59.43 & 59.71 & 773.8 \\
SetNav-CR & 58.29 & 61.43 & 61.43 & 495.3 \\
\midrule
\textbf{WikiSetRisk (Ours)} & \textbf{62.86} & \textbf{64.86} & \textbf{65.43} & 747.6 \\
\bottomrule
\end{tabular}
\caption{Prospective MuSiQue results ($N=350$, $B=5$).  WikiSetRisk obtains the best model-only completeness under page identity, strict source-span provenance, and the frozen human-verified overlay.  API tok. is the mean per query; bold marks column-best completeness.}
\label{tab:main}
\end{table}

Post-confirmation zero-API diagnostics remain substantially weaker:
title-seeded personalized PageRank and a frozen relevance--connectivity beam
obtain 32.29\% and 31.43\% Complete@5, respectively.  Full sensitivity results
are in the supplementary material.

\subsection{Mechanism Ablations and Matched Controls}

The mechanism audit tests whether links add value beyond an extra LLM call and
whether selective routing reduces AlwaysGraph's cost.
Table~\ref{tab:mechanism} organizes the dated-snapshot bank as graph-exposure
endpoints (Never/Always), matched controls (Random/Confidence/Self), and
EdgeGate (ours).
Relative to NeverGraph, EdgeGate improves Complete@5 by 5.43 points
($[2.86,8.29]$; 22 wins, 3 losses) and SourceSpanComplete by 4.00
($[1.43,6.86]$).  Graph input is not merely a second chance to prompt the
model: at matched calls, EdgeGate is 4.29 points above no-link self-refinement
($[2.00,6.86]$; exact paired $p=.00149$).  HumanVerifiedComplete preserves both findings:
EdgeGate beats NeverGraph by 4.57 points ($[2.00,7.43]$) and self-refinement
by 3.43 ($[0.86,6.29]$).

\begin{table}[t]
\centering
\small
\setlength{\tabcolsep}{3pt}
\begin{tabular}{@{}lrrrrr@{}}
\toprule
& \multicolumn{3}{c}{Complete@5 (\%)} & \multicolumn{2}{c}{Controller cost} \\
\cmidrule(lr){2-4}\cmidrule(l){5-6}
Policy & Page & Span & Human & Trigger & Tokens \\
\midrule
NeverGraph & 58.00 & 61.14 & 61.14 & 0.00 & 490.5 \\
AlwaysGraph & 65.71 & 66.29 & 66.86 & 100.00 & 1106.8 \\
\midrule
RandomGate & 61.35 & 63.47 & 63.69 & 42.57 & 752.9 \\
ConfidenceGate & 61.14 & 63.43 & 63.43 & 42.57 & 748.6 \\
EdgeGate-Self & 59.14 & 61.71 & 62.29 & 42.57 & 704.0 \\
\textbf{EdgeGate (Ours)} & \textbf{63.43} & \textbf{65.14} & \textbf{65.71} & 42.57 & 748.0 \\
\bottomrule
\end{tabular}
\caption{Pinned mechanism bank ($N=350$).  NeverGraph and AlwaysGraph are cost endpoints; the remaining policies share a 42.57\% trigger rate.  Bold marks our policy and its best completeness within the matched-rate block.  Tokens are mean API tokens per query and include rejected proposals.}
\label{tab:mechanism}
\end{table}

AlwaysGraph is 1.14 human-verified points above EdgeGate, with the corresponding
AlwaysGraph-minus-EdgeGate CI $[-1.14,3.43]$, but uses a graph proposal on
every query; EdgeGate uses 32.4\% fewer mean tokens.  EdgeGate also has positive
matched-rate point estimates over ConfidenceGate (+2.29, $[-0.29,4.86]$) and
RandomGate (+2.02, nested CI $[-1.14,5.43]$), although both intervals cross
zero.  The edge score ranks proposal wins better than confidence under page
identity (AUROC .672 vs .544): observed win rate falls from 25.0\% at $R_G=1$
to 1.9\% at $R_G=0$.  A post-hoc operating-point sweep gives
(HumanVerifiedComplete@5, mean tokens) of (63.71, 552), (65.71, 748),
(66.57, 885), and (66.86, 1107) for $\tau=1,.75,.5,0$, respectively.
These results identify fragmentation as an informative, low-cost
graph-retrieval opportunity signal while leaving optimal routing timing open.
Matched component and largest-component gates reach 63.43\% and 63.71\%; as
post-confirmation alternatives, they generate hypotheses rather than replace
the frozen gate.

\subsection{Order Stability and Adaptive Routing}

Candidate order does not explain the graph-specific effect.  Across frozen
permutations 1, 4, and 7, Graph-minus-Self Complete@5 is
+0.86/+4.29/+4.00 points, and Graph-minus-Never is
+1.71/+5.43/+5.71.  Averaging the paired effect within qid before resampling
gives a pooled Graph-minus-Self effect of +3.05 points
($[1.24,4.95]$).  All prespecified status, valid-cardinality, and under-fill
checks pass.

On a separately frozen realization, the constrained one-step sufficiency
adaptation improves
over NeverGraph by 4.29 points ($[1.71,6.86]$), but exactly matches a
trigger-rate-matched confidence router; its difference from EdgeGate is
$-1.14$ points ($[-3.71,1.43]$).  This independently confirms the value of
adaptive refinement; on this realization, sufficiency timing matches the
confidence control, while EdgeGate reaches the higher point estimate.  Full
matched controls and costs are reported in the appendix.

\subsection{Cost and Proposal-Acceptance Boundary}

Selective invocation recovers most of AlwaysGraph's completeness at materially
lower controller cost.  In the main mechanism bank, EdgeGate invokes 42.6\% of AlwaysGraph's proposal
calls, reducing mean tokens from 1106.8 to 748.0 and latency from 2729 to
1951 ms.  All graph and self actions are parsed and charged.  AcceptValidK
selects all 149 valid proposals, whereas edge-gain selection uses 71; their
Page/Span/Human completeness is 63.71/65.14/65.71 versus
63.43/65.14/65.71.  The edge-gain check therefore enforces gold-free selection
validity and nondecreasing induced support rather than supply the headline
accuracy gain.  Full cost and proposal-acceptance analyses are supplementary.

\subsection{Cross-Dataset and Cross-Model-Family Replication}

The positive retrieval direction transfers across datasets and model families.
Table~\ref{tab:replications} tests these two axes of robustness.  On HotpotQA,
the budget-normalized trigger raises Complete@2 from 78.33\% to
83.33\%, a 5.00-point gain with CI $[1.67,9.17]$ and six wins against no
losses.  On the same 350 MuSiQue artifacts, the Qwen3.7-Max alias raises Complete@5
from 63.43\% to 66.57\% (+3.14 points, $[0.57,6.00]$; 17 wins and 6
losses).  DeepSeek-V4-Pro raises
Complete@5 from 53.71\% under repaired Primary to 58.00\% under graph
refinement (+4.29 points, $[1.43,7.14]$).  More importantly, graph exposure
beats a matched-call no-link Self control by 3.14 points
($[0.57,5.71]$; 16 wins, 5 losses; exact $p=.0266$).  Source-span and
human-verified Graph-minus-Self gains are both +2.29 points, with intervals
$[-0.29,4.86]$.  This isolates model-family transfer on fixed artifacts; a
separate experiment below varies both qids and compiler.

A separately frozen pipeline holdout uses 240 new MuSiQue train-split qids
compiled by qwen3.7-max-2026-06-08.  Under the shared gate and proposal-acceptance rule,
graph proposals are +2.50 page points above matched-call no-link refinement
and NeverGraph, but both CIs are $[-0.83,5.83]$ (primary exact $p=.210$).
The direction is consistent with the main result, while the interval crossing
zero marks this arm as robustness evidence rather than a second confirmatory
claim.

\begin{table}[t]
\centering
\small
\setlength{\tabcolsep}{3.5pt}
\begin{tabular}{@{}llrrr@{}}
\toprule
Setting & Model & Primary & \textbf{Ours} & $\Delta$ \\
\midrule
MuSiQue, B=5 & Qwen-Plus alias & 58.29 & \textbf{62.86} & \textbf{+4.57} \\
MuSiQue, B=5 & Qwen-Max alias & 63.43 & \textbf{66.57} & \textbf{+3.14} \\
MuSiQue, B=5 & DeepSeek-V4-Pro & 53.71 & \textbf{58.00} & \textbf{+4.29} \\
HotpotQA, B=2 & Qwen-Plus alias & 78.33 & \textbf{83.33} & \textbf{+5.00} \\
\bottomrule
\end{tabular}
\caption{Cross-dataset and cross-model Page Complete@B.  Ours denotes WikiSetRisk; Primary and WikiSetRisk are percentages and $\Delta$ is measured in percentage points.  The page-identity CI for each row has a positive lower bound (intervals in text).}
\label{tab:replications}
\end{table}

\subsection{Candidate-Size Stress}

The graph-specific gain persists as the visible directory expands.
Table~\ref{tab:stress} expands 120 frozen directories with nested query-blind
distractors.  The Primary action sees every title, while Graph and matched Self
receive the same deterministic frontier of at most 40 titles.  Graph-minus-Self
is positive at every size and increases from +2.50 to +7.50 points; the pooled
qid-cluster effect is +6.04 points ($[2.71,9.79]$).  Graph-minus-Never is also
positive at every size (pooled +7.92, $[4.17,12.08]$).  The mean graph-proposal
prompt remains between 592 and 968 tokens as the Primary directory grows.
This demonstrates that the bounded local frontier preserves the graph-specific
effect while capping proposal-side context as the visible directory grows.

\begin{table}[t]
\centering
\small
\setlength{\tabcolsep}{4pt}
\begin{tabular}{@{}rrrrr@{}}
\toprule
$|V|$ & Never & \textbf{Graph} & Self & \textbf{Graph$-$Self} \\
\midrule
20  & 56.67 & \textbf{59.17} & 56.67 & \textbf{+2.50} \\
50  & 50.83 & \textbf{57.50} & 50.83 & \textbf{+6.67} \\
100 & 40.83 & \textbf{52.50} & 45.00 & \textbf{+7.50} \\
200 & 38.33 & \textbf{49.17} & 41.67 & \textbf{+7.50} \\
\bottomrule
\end{tabular}
\caption{Page Complete@5 (\%) under nested query-blind candidate expansion ($N=120$ per size).  Graph is our bounded proposal branch and exceeds matched Self at every size (pooled +6.04 points, 95\% CI $[2.71,9.79]$); both share a 40-title frontier.}
\label{tab:stress}
\end{table}

\section{Discussion and Limitations}

\paragraph{Graph-conditioned retrieval as bounded refinement.}
Across prospective, matched-call, order, candidate-size, dataset, and model
audits, one graph-aware proposal consistently improves complete-set retrieval.
The proposal bank shows that the gain comes from linked structure rather than a
generic second prompt.  This supports a design principle for compiled-Wiki
agents: deploy one graph-conditioned retrieval action around a strong joint
selector instead of making graph traversal the default retrieval path.

\paragraph{Retrieval routing and proposal-acceptance boundary.}
EdgeGate skips graph calls on 57.4\% of questions and occupies a favorable
quality--cost point.  Its matched-rate advantages over random and confidence
routing are positive but unresolved, so we claim a transparent structural
router rather than universally optimal timing.  The acceptance rule guarantees
valid selections with nondecreasing induced-edge support.  Both decisions are
query-local and never mutate the compiled Wiki or persistent knowledge.

\paragraph{Scope and future scaling.}
The query-withheld, question-organized evaluation isolates navigation from
indexing but leaves shared-corpus retrieval as future work.  Candidate expansion
tests 200 pages rather than Web-scale indexing; fixed-reader gains remain
unresolved.  Each action has one API realization and budgets are
$B\in\{2,5\}$; the appendix records full measurement boundaries.

\paragraph{AI-assistance disclosure.}
Generative AI assisted code, experiments, language editing, and figure
iteration; the authors verified all outputs and take full responsibility.

\section{Conclusion}

To address the problem of acquiring complete evidence sets before page
contents are visible, we propose \textsc{WikiSetRisk}, a no-training
controller that frames pre-read Wiki retrieval as bounded graph-action
allocation.  Experimental results show that one selective graph-conditioned
action improves complete-set acquisition across datasets, model families,
candidate orders, and directory scales while using 32.4\% fewer tokens than
AlwaysGraph.  These findings establish selective graph refinement as a
practical bridge between title-only set planning and costly graph retrieval.

\section*{Acknowledgments}
This work was supported by the National Natural Science Foundation of China
(Grant No. U24B20144).

\bibliography{wikisetrisk_refs}

\end{document}